\documentclass[a4paper,11pt]{article}
\usepackage{pos}
\usepackage{amsmath}
\usepackage{bm}
\usepackage{graphicx}

\title{Direct and indirect inverse-Laplace strategies for spectral reconstruction}

\author[a]{Marco Aliberti}
\author[a]{Francesco Di Renzo}
\author[a]{Petros Dimopoulos}
\author*[a]{Demetrianos Gavriel}
\author[a]{Jose Alejandro Vidal Maxia}

\affiliation[a]{Dipartimento di Scienze Matematiche, Fisiche e Informatiche, Universit\`a di Parma and INFN, Gruppo Collegato di Parma, I-43124 Parma, Italy}

\emailAdd{marco.aliberti@unipr.it}
\emailAdd{francesco.direnzo@unipr.it}
\emailAdd{petros.dimopoulos@unipr.it}
\emailAdd{demetrianos.gavriel@unipr.it}
\emailAdd{josealejandro.vidalmaxia@unipr.it}

\abstract{Reconstructing spectral information from Euclidean lattice correlators is a long-standing inverse problem in lattice QCD. The correlator is related to the underlying spectrum through a Laplace transform, but inverting this relation from finite and noisy data is severely ill-conditioned. In this contribution, we discuss two complementary strategies for approaching this problem. Direct methods reconstruct a regularized spectral representation or finite-resolution observable from the correlator; peak locations may then be read as diagnostics of that reconstruction. Indirect methods first infer an effective finite set of energies and amplitudes and may then construct the corresponding smeared spectrum. We test these strategies on data from three toy-model correlators using two direct and two indirect methods. We also apply our new indirect method to five NPLQCD correlator channels and obtain lowest-energy estimates, testing the workflow on realistic lattice data.}

\FullConference{The 43rd International Symposium on Lattice Field Theory (Lattice 2026)\\
July 26 to August 1, 2026\\
University of Maryland, College Park, USA\\}

\begin{document}

\maketitle

\section{Introduction}
\label{sec:introduction}

Spectral information in lattice QCD is encoded in Euclidean correlation functions. For the zero-temperature lattice correlators considered here, one may write
\begin{equation}
  C(t)=\int_{0}^{\infty} dE\, e^{-Et}\rho(E) .
  \label{eq:spectral_representation}
\end{equation}
In a finite spatial volume the spectrum is discrete,
\begin{equation}
  \rho(E)=\sum_{n} Z_n\,\delta(E-E_n), \qquad
  Z_n=|\langle 0 | O | n\rangle|^2 \ge 0 ,
  \label{eq:finite_volume_spectrum}
\end{equation}
for an interpolating operator $O$ with positive spectral weights. The formal representation is simple, but the inverse problem is not. The exponential kernel damps high-energy information, the number of Euclidean-time samples is finite, and statistical errors grow in the region where excited-state contributions are most suppressed. These features make lattice spectral reconstruction a difficult, ill-posed problem.

In these proceedings, we contrast two practical strategies for reconstructing spectral densities. In a direct strategy, one first defines a regularized spectral object, for example a smeared density or an inverse-Laplace-domain representation, and reconstructs that object from the correlator. Peak positions can then be extracted from the reconstructed representation, but they are derived diagnostics. In an indirect strategy, one first builds a finite exponential representation and interprets the fitted energies and weights as an effective spectral model. Such energies are useful when they are stable, but they should not automatically be identified with the full finite-volume spectrum when the data are noisy or the levels are crowded. In these cases, smeared spectral densities can still provide meaningful comparison targets. To put the outputs on common ground, we compare all methods through smeared spectral densities with the same resolution kernel.

\section{Reconstruction strategies}
\label{sec:strategies}

\subsection{Indirect finite-state extraction}
\label{subsec:indirect}

The indirect approach starts from the finite-window ansatz
\begin{equation}
  C(t) \simeq \sum_{k=1}^{K} Z_k e^{-E_k t}, \qquad Z_k\ge 0 .
  \label{eq:finite_exponential}
\end{equation}
Equation~(\ref{eq:finite_exponential}) has the same form as the finite-volume spectral representation in Eq.~(\ref{eq:finite_volume_spectrum}), but the equality is only approximate in a numerical analysis with finite time range, noise, and an imperfect operator basis. The native output is the finite set $\{E_k,Z_k\}$, and regularization enters through choices such as the time window, rank or order selection, and stability cuts. A fitted pole can therefore be a stable effective degree of freedom rather than an isolated QCD energy level. For this reason, a pole list is meaningful only together with its stability under changes of the time window and bootstrap resampling. Prony, matrix-pencil, Lanczos, generalized-eigenvalue, and Hankel-based formulations exploit this common finite-exponential structure, but differ in how they construct and truncate the reduced eigenvalue problem and control noise-induced modes \cite{Fischer:2020}. 

For the controlled benchmarks, we use the Truncated Hankel Correlator (THC) method \cite{Ostmeyer:2025} as our reference indirect approach. THC first constructs a low-rank approximation to the maximal correlator Hankel matrix, whose entries are built from shifted correlator samples, and then solves a Prony generalized eigenvalue problem. The generalized eigenvalues encode the exponential factors, schematically $\lambda_k\simeq \exp(-E_k\Delta t)$, after which amplitudes are obtained from the time-domain correlator. In the tests below, THC is used as a blind order-selection procedure.

We also propose a new indirect method, denoted z-RCNW. For equally spaced times,
\begin{equation}
  C_n=C(n\Delta t) \simeq \sum_{k=1}^K Z_k q_k^n,
  \qquad q_k=e^{-E_k\Delta t}, \qquad 0<q_k<1 .
  \label{eq:z_space}
\end{equation}
The finite $z$-transform is
\begin{equation}
  G_N(z)=\sum_{n=0}^{N-1} C_n z^{-n}
      \simeq
      \sum_{k=1}^K Z_k \frac{1-(q_k/z)^N}{1-q_k/z}.
  \label{eq:z_transform}
\end{equation}
For $|z|>q_k$ and $(q_k/z)^N\ll 1$,
\begin{equation}
  G_N(z)\simeq\sum_{k=1}^K Z_k\,\frac{z}{z-q_k},
  \label{eq:z_rational}
\end{equation}
which is a rational function of $z$ whose poles are the factors $q_k$. z-RCNW therefore treats energy extraction as a stable-pole selection problem in the $z$ plane. A rational model is fit to sampled values of $G_N(z)$. Its stable real poles inside the unit circle give the energies
$E_k=-\log q_k/\Delta t$, and the amplitudes are then refined in the time domain.

The rational stage uses a robust consensus noise-weighted (RCNW) workflow. An ensemble of candidate Pad\'e approximants is constructed from the transformed data, and their residues are refitted with a regularized least-squares problem that accounts for the noise level of the input samples. Candidate poles are then screened using physical constraints, fit quality, and stability across the candidate ensemble. Nearby surviving poles are clustered, representative pole positions are refined by variable projection, and a Bayesian information criterion (BIC) is used to choose the final effective order. The z-RCNW selection used below applies a data-driven physical-state cap and no fixed split-step cap. This sequence makes the retained pole set a stability-filtered effective representation rather than the output of a single rational fit.

\subsection{Direct spectral reconstruction}
\label{subsec:direct}

Direct methods differ from the finite-state strategies above in their primary reconstruction target: they reconstruct a regularized spectral object before any peak-level interpretation. One direct target is a smeared spectral density,
\begin{equation}
  \rho_{\sigma}(\omega) =
  \int_0^\infty dE\, \Delta_\sigma(\omega,E)\rho(E),
  \label{eq:smeared_density}
\end{equation}
where $\omega$ is the reconstruction energy variable and $\Delta_\sigma$ is a chosen resolution kernel.

One commonly used direct method is the Hansen--Lupo--Tantalo (HLT) method \cite{Hansen:2019}, which determines coefficients $g_t(\omega)$ such that
\begin{equation}
  \widehat{\rho}_{\sigma}(\omega) =
  \sum_t g_t(\omega) C(t), \qquad
  R_\sigma(\omega,E)=\sum_t g_t(\omega)e^{-Et}
  \label{eq:linear_functional}
\end{equation}
approximates Eq.~(\ref{eq:smeared_density}) by making the response kernel $R_\sigma$ close to $\Delta_\sigma$ while controlling statistical noise amplification. A narrow target kernel improves energy resolution but usually requires larger coefficients $g_t(\omega)$, which amplify the covariance of the correlator.  A broader kernel is less ambitious spectrally but can be more stable statistically. The coefficients minimize $W(\lambda)=(1-\lambda)A[g]+\lambda B[g]$, where $A$ measures the distance of $R_\sigma$ from $\Delta_\sigma$ and $B$ the statistical variance of the estimate. We choose $\lambda$ separately at each energy $\omega$, at the maximum of $W(\lambda)$, where $A=B$ \cite{Hansen:2019}.

We also propose a new direct strategy, denoted as the inverse-Laplace-domain fitting (ILDF) algorithm, building on a quadrature-based Laplace-inversion framework \cite{Aliberti:2026}. ILDF does not first extract a finite set of poles from the Euclidean correlator. Instead, it first maps the correlator to a regularized inverse-Laplace representation. In the implementation used here, the transform ${\cal T}_{\lambda}$ is constructed by discretizing the Laplace kernel with a Gauss--Laguerre quadrature and solving the resulting inverse problem with Tikhonov regularization,
\begin{equation}
  {\cal T}_{\lambda}[f]
  =
  \arg\min_{\bm u}
  \left\{
  \left\|\bm K_{\rm GL}\bm u-\bm f\right\|_2^2
  +\lambda^2\left\|\bm u\right\|_2^2
  \right\},
  \label{eq:ildf_tikhonov}
\end{equation}
where $\bm K_{\rm GL}$ denotes the Gauss--Laguerre discretization of the Laplace operator and $\lambda$ is the Tikhonov parameter. The same transform is applied to the data and to single-exponential templates,
\begin{equation}
  \bm A_{\rm data}={\cal T}_{\lambda}[C], \qquad
  \bm A_{\rm rec}=\sum_j w_j {\cal T}_{\lambda}[e^{-E_jt}],\quad w_j\ge 0 ,
  \label{eq:ildf_transform}
\end{equation}
and the fit minimizes the transformed-space mismatch $\|\bm A_{\rm data}-\bm A_{\rm rec}\|_2$. For a chosen set of energies, the weights are obtained by non-negative least squares. The parameter $\lambda$ controls how strongly unstable inverse-Laplace components are suppressed before this decomposition is attempted. In practice, the transform is repeated for a small grid of rescalings of the time variable, which shift the quadrature nodes, and averaged over two overlapping time ranges, so that the fit uses a denser set of inverse-Laplace-space points. The retained energies and weights are therefore a peak-level summary of the reconstructed transformed object. ILDF is included only for noiseless tests here; a noisy ILDF analysis with bootstrap and covariance propagation is in progress.

\section{Controlled benchmarks}
\label{sec:toys}

\subsection{Setup and protocol}
\label{subsec:toy_setup}

The controlled tests use three finite-volume spectra in lattice units,
\begin{align}
  {\rm easy:}   &\quad E=\{0.20,0.55,0.90\},&
                    Z&=\{0.50,0.30,0.20\}, \nonumber\\
  {\rm medium:} &\quad E=\{0.12,0.20,0.50,0.85\},&
                    Z&=\{0.40,0.30,0.20,0.10\}, \nonumber\\
  {\rm hard:}   &\quad E=\{0.38,0.42,0.45,0.49,0.52,0.55\},&
                    Z&=\{0.24,0.20,0.17,0.15,0.13,0.11\}.
  \label{eq:toy_spectra}
\end{align}
The easy model has three well separated states.  The medium model contains a nearby low-energy pair.  The hard model contains six crowded states, so even noiseless data should be interpreted at finite resolution unless the smearing width is narrow enough to resolve the cluster.

Correlators are generated for $0\le t\le 32$. For the noisy benchmark, we generate 100 independent synthetic measurements with time-diagonal Gaussian fluctuations, choosing their variance such that the ensemble mean has approximately one-percent relative uncertainty at each time. This deliberately simplified noise model is intended to test algorithmic robustness rather than reproduce the full covariance structure of lattice correlators. Schematically,
\begin{equation}
  \begin{aligned}
  C_j(t)&=C(t)+\eta_j(t), \qquad
  \eta_j(t)\sim{\cal N}\!\left(0,\sigma_{\rm meas}^2(t)\right),\\
  \sigma_{\rm meas}(t)&=0.01\sqrt{N_{\rm meas}}\,|C(t)|,
  \qquad j=1,\ldots,N_{\rm meas}, \qquad N_{\rm meas}=100 .
  \end{aligned}
  \label{eq:toy_noise}
\end{equation}
The 100 bootstrap inputs are means formed by resampling these measurements with replacement. THC, z-RCNW and HLT use the same bootstrap-mean correlator replicas. For the associated uncertainty information, THC and z-RCNW use the standard error of the mean (SEM), whereas HLT uses the measurement-level sample standard deviation, as in its original formulation \cite{Hansen:2019}. The HLT parameter $\lambda(\omega)$ is selected on the full-sample mean and held fixed across the bootstrap replicas.

Density-level comparisons use the Gaussian resolution kernel
\begin{equation}
  \Delta_{\sigma_E}(\omega,E)
  =
  \frac{1}{\sqrt{2\pi}\sigma_E}
  \exp\!\left[-\frac{(\omega-E)^2}{2\sigma_E^2}\right].
  \label{eq:gaussian_kernel}
\end{equation}
The toy comparisons below use $\sigma_E=0.05$ unless stated otherwise.

The exact smeared spectral densities $\rho_\sigma^{\rm exact}(\omega)$, shown as black curves in Figs.~\ref{fig:noiseless_smeared_density} and \ref{fig:noisy_smeared_density}, are the target used to compare methods with different native outputs. HLT directly estimates a finite-resolution density for this common Gaussian kernel, while the finite-state outputs of THC and z-RCNW are convolved with that kernel. ILDF is treated as a direct method because its primary fit is performed in inverse-Laplace space; for the density-level comparison, its peak summary is convolved with the same Gaussian kernel.

\subsection{Noiseless reconstruction}
\label{subsec:toy_exact}

THC and z-RCNW, together with the peak summary derived from the ILDF reconstruction, recover the expected structures for the easy and medium spectra. In the hard spectrum, all three peak-level summaries return six states close to the exact energies, although the smeared-density comparison is the more robust diagnostic.

\begin{figure}[!t]
  \centering
  \includegraphics[width=0.80\textwidth]{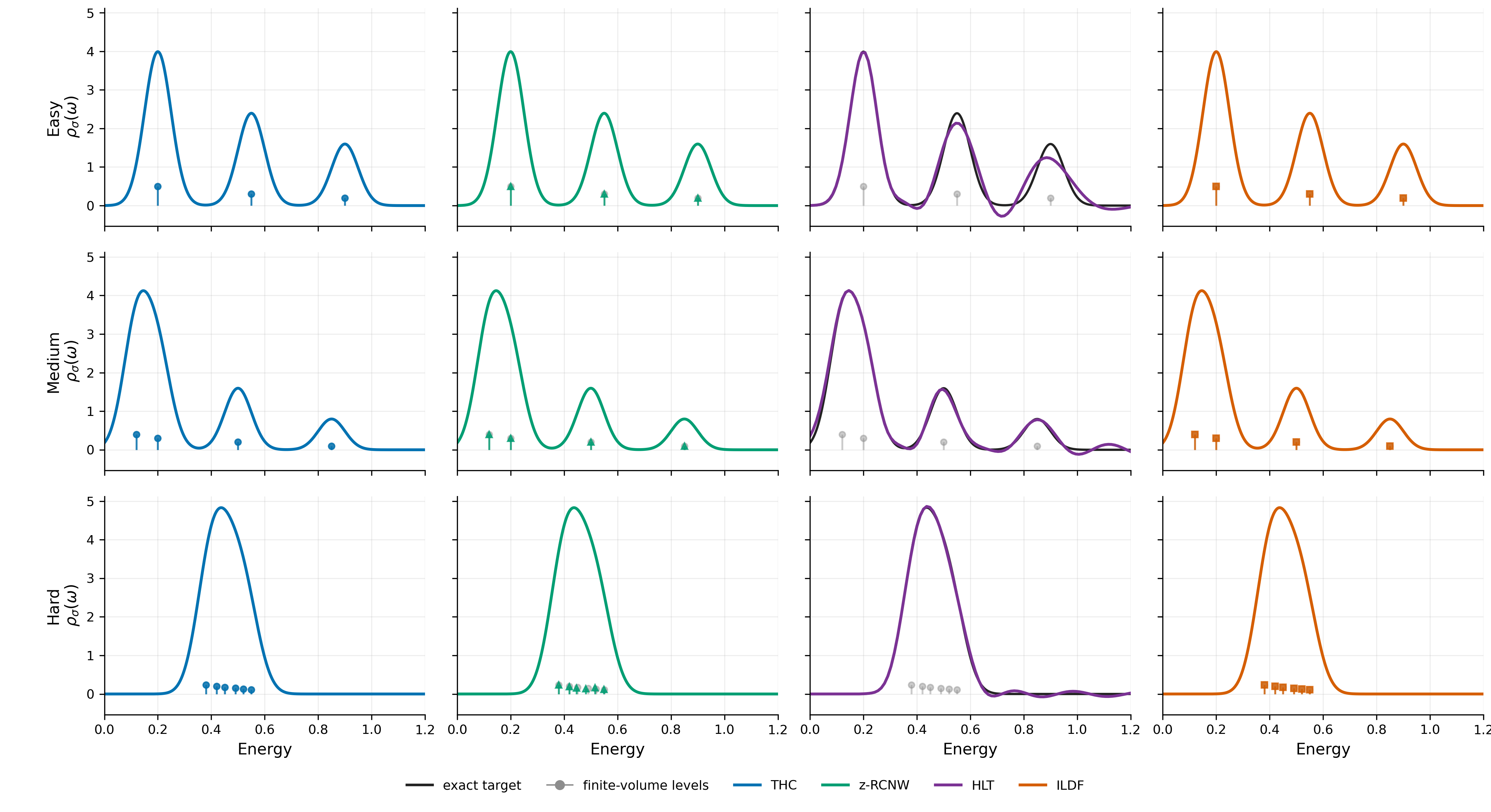}
  \caption{Noiseless smeared-density reconstructions at $\sigma_E=0.05$. Rows show the easy, medium, and hard spectra; columns show THC, z-RCNW, HLT, and ILDF.}
  \label{fig:noiseless_smeared_density}
\end{figure}

Figure~\ref{fig:noiseless_smeared_density} displays the density-level comparison at $\sigma_E=0.05$. Table~\ref{tab:toy_density_errors} summarizes the same comparison through the integrated absolute density difference
\begin{equation}
  \Delta_{\rho} =
  \int_0^{1.2} d\omega\,
  \left|\rho_{\sigma}^{\rm rec}(\omega)-\rho_{\sigma}^{\rm exact}(\omega)\right|.
  \label{eq:density_error}
\end{equation}
This integration range contains all toy levels and the relevant Gaussian tails at $\sigma_E=0.05$.

The noiseless errors in Table~\ref{tab:toy_density_errors} should not be interpreted as a general ranking of the methods. The toy correlators are generated exactly by finite sums of exponentials. THC and z-RCNW directly exploit this structure, whereas HLT reconstructs a regularized finite-resolution density without assuming a finite pole model; ILDF follows a separate regularized inverse-Laplace route. For noiseless data $B=0$, so the HLT coefficients do not depend on $\lambda(\omega)$, and the HLT error measures how well 32 time slices reproduce the Gaussian kernel. The very small noiseless errors are therefore method-specific recovery checks. The one-percent-noise comparison below is the more informative finite-resolution benchmark.

\begin{table}[t]
\centering
\scriptsize
\resizebox{\textwidth}{!}{%
\begin{tabular}{|c|cccc|ccc|}
\hline
Model &
\multicolumn{4}{c|}{Noiseless, $\sigma_E=0.05$} &
\multicolumn{3}{c|}{1\% bootstrap mean $\pm1$ SD, $\sigma_E=0.05$}\\
\cline{2-8}
 & THC & z-RCNW & HLT & ILDF & THC & z-RCNW & HLT\\
\hline
Easy   & $1.08\times10^{-12}$ & $7.71\times10^{-14}$ & $1.34\times10^{-1}$ & $3.51\times10^{-6}$ & $0.569\pm0.146$ & $0.563\pm0.088$ & $0.702\pm0.027$\\
Medium & $2.71\times10^{-12}$ & $3.90\times10^{-14}$ & $6.77\times10^{-2}$ & $7.06\times10^{-6}$ & $0.641\pm0.092$ & $0.550\pm0.116$ & $0.454\pm0.052$\\
Hard   & $2.87\times10^{-7}$  & $4.12\times10^{-6}$  & $3.82\times10^{-2}$ & $3.41\times10^{-6}$ & $0.415\pm0.152$ & $0.192\pm0.135$ & $0.564\pm0.085$\\
\hline
\end{tabular}%
}
\caption{Integrated absolute smeared-density error $\Delta_{\rho}$ at $\sigma_E=0.05$. Noiseless entries are single-reconstruction values. Noisy entries report the mean $\pm1$ sample standard deviation over 100 bootstrap replicas generated from one ensemble of 100 synthetic measurements.}
\label{tab:toy_density_errors}
\end{table}

\subsection{One-percent-noise reconstruction}
\label{subsec:toy_noise}

At one-percent uncertainty on the correlator mean, the finite-state methods still reproduce the correlator over the fitted time range, but the number of retained poles is no longer a stable observable.  Across the 100 bootstrap replicas, THC returns a median of two effective states for all three spectra.  The z-RCNW output gives median returned state counts of two, three, and two for the easy, medium, and hard spectra.

\begin{figure}[!t]
  \centering
  \includegraphics[width=0.80\textwidth]{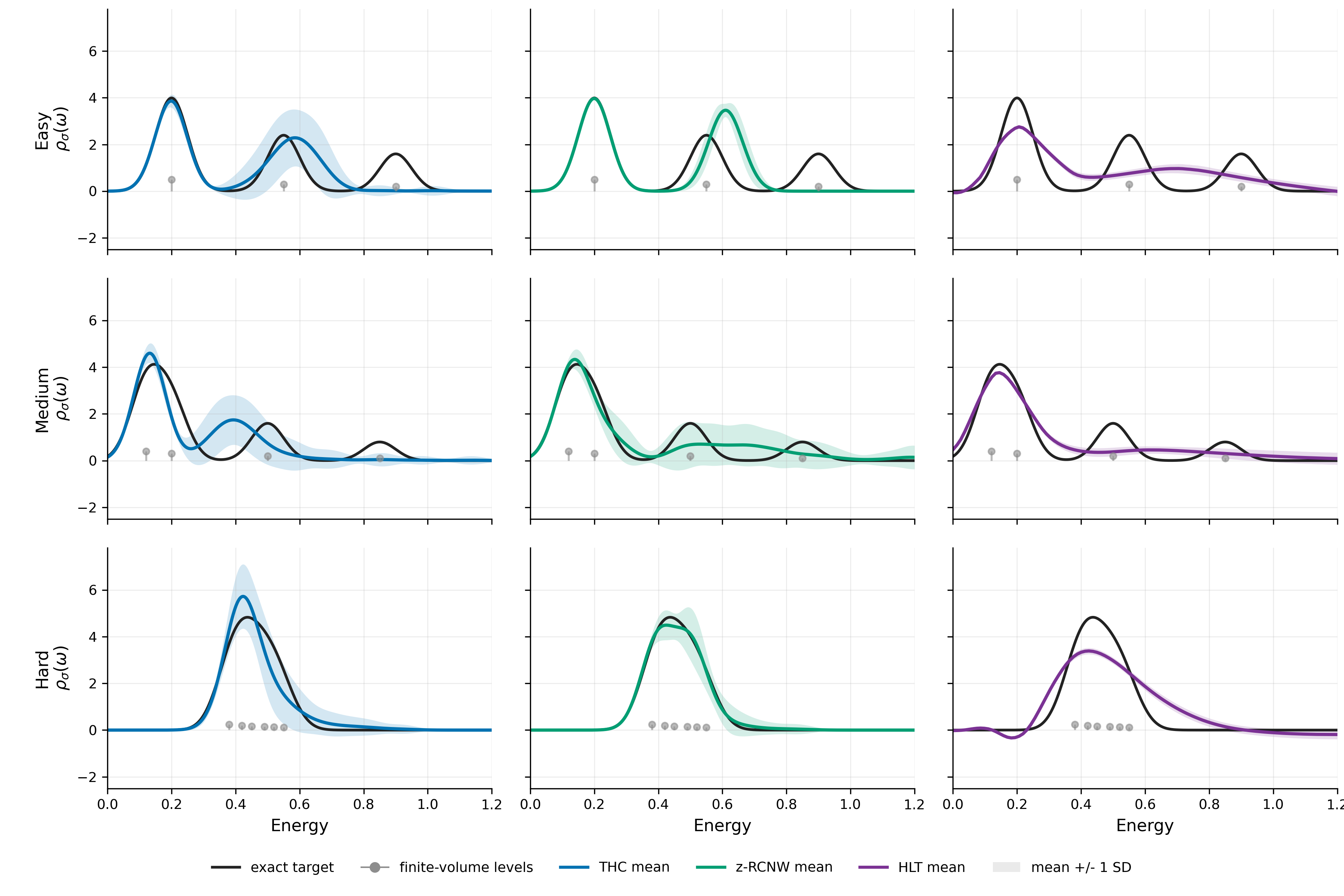}
  \caption{One-percent-noise smeared-density reconstructions at $\sigma_E=0.05$. Rows show the easy, medium, and hard spectra; columns show THC, z-RCNW, and HLT. Bands show the mean over 100 bootstrap replicas $\pm1$ sample standard deviation.}
  \label{fig:noisy_smeared_density}
\end{figure}

Figure~\ref{fig:noisy_smeared_density} shows the noisy finite-resolution comparison at $\sigma_E=0.05$. The right half of Table~\ref{tab:toy_density_errors} quantifies this comparison: z-RCNW has the smallest mean $\Delta_{\rho}$ for the easy and hard spectra ($0.563$ and $0.192$), HLT for the medium one ($0.454$), and HLT has the smallest spread in all three. In the easy spectrum, no method recovers the level at $E=0.90$ as a separate peak at this noise level, and z-RCNW places the second peak at $\omega\simeq0.61$ instead of $0.55$, a shift larger than its replica-to-replica spread.  At this resolution the dominant spectral structures are more stable than the unsmeared pole lists.  The hard model is the clearest example: the exact six-level cluster appears as one broad structure, and both indirect methods reconstruct the corresponding finite-resolution feature more reliably than they reconstruct six separate energies.  The smaller spread of HLT does not remove its finite-resolution bias, which remains configuration-dependent, so we interpret HLT only as a regularized density estimator whose resolution and noise amplification must be assessed together.

\section{Application to NPLQCD correlator constructions}
\label{sec:nplqcd}

To test z-RCNW on lattice data, we apply it to the five correlator constructions of Table~1 of Ref.~\cite{Detmold:2026}, computed on a single ensemble with $m_\pi\sim 800$~MeV, and ask whether it recovers a stable lowest-energy estimate. The data are taken from the publicly available material of Ref.~\cite{Detmold:2026}. The constructions are the single-nucleon correlator $N$, two single two-nucleon correlators labeled $(I=1,1D)$ and $(I=0,1D)$, and two correlator matrices of dibaryon and hexaquark operators, of dimension 3 for $I=1$ and 10 for $I=0$, labeled $(I=1,3D)$ and $(I=0,10D)$. In Ref.~\cite{Detmold:2026} the authors analyze the single correlators with the Lanczos method and the correlator matrices with block Lanczos \cite{Wagman:2024,Hackett:2024}, and quote the median Lanczos ground-state energy together with bounds on the gap to the true level. For the correlator matrices, we first solve a generalized eigenvalue problem and apply z-RCNW to the correlator projected on the ground state. There are 327 delete-one-block jackknife replicas for each construction, and the projection, window selection, and reconstruction are repeated in each replica.

\begin{figure}[!t]
  \centering
  \includegraphics[width=0.84\linewidth]{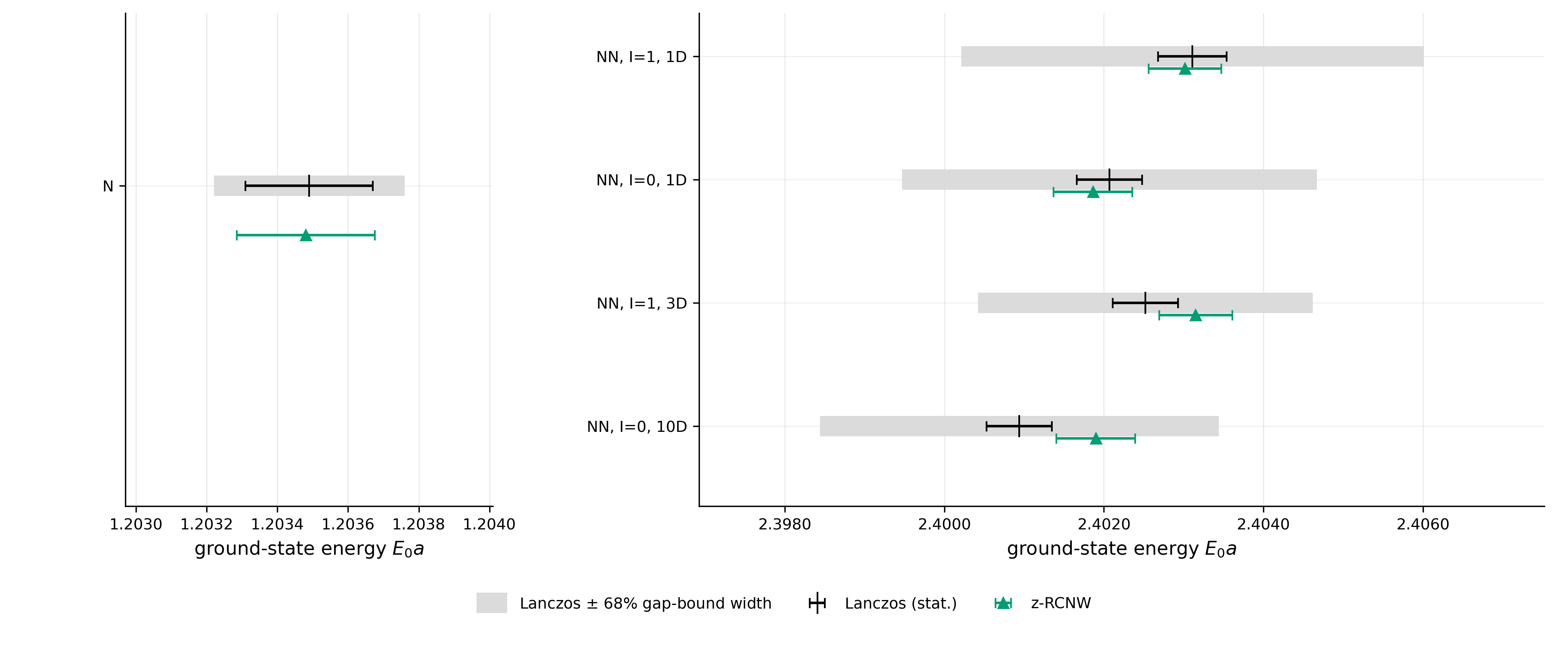}
  \caption{Lowest energy from z-RCNW compared with the Lanczos results of Ref.~\cite{Detmold:2026}, for the $N$ construction (left) and the four $NN$ constructions (right). The gray band spans the Lanczos value $\pm$ the width of the 68\% gap bound quoted in Ref.~\cite{Detmold:2026}.}
  \label{fig:nplqcd_ground_state}
\end{figure}

The comparison is summarized in Table~\ref{tab:nplqcd_ground_states}. The lowest state is detected in all 327 jackknife replicas for all five constructions. Adding the Lanczos statistical errors and the z-RCNW jackknife errors in quadrature, the differences of the ground-state energies range from $0.03$ to $1.49$ in units of the combined error. Both estimates are obtained from the same gauge configurations, so their difference is correlated and this ratio is a reference scale rather than a significance.

The quantity of physical interest in the two-nucleon channels is the energy shift $\Delta E=E_0^{NN}-2E_0^{N}$. The nucleon and two-nucleon correlators are computed on the same configurations, so we evaluate $\Delta E$ replica by replica. Its jackknife error, about $2\times10^{-4}$, is half the error of the two-nucleon energy alone. In the two $1D$ constructions, the z-RCNW shifts agree with those formed from the central values of Ref.~\cite{Detmold:2026} within $0.4$ and $0.8$ jackknife errors. In the $3D$ and $10D$ constructions, the z-RCNW shifts stay close to the $1D$ values of the same isospin, while the block Lanczos shifts are lower by $6.5\times10^{-4}$ and $9.8\times10^{-4}$. These are $3.1$ and $4.3$ jackknife errors of the z-RCNW shift, or $15$--$16\%$ of the shift itself. Ref.~\cite{Detmold:2026} does not quote the uncertainty of $\Delta E$, so we do not combine the two errors. Whether the difference comes from excited states remaining in the projected correlators used here or from the different treatment of nearby levels requires a combined analysis that we leave to future work. The comparison is a test of z-RCNW on lattice data, not a new spectroscopy result, since it provides no correlated fit, no systematic error from the window or model order, and no independent replacement of the published analysis.

\begin{table}[t]
\centering
\scriptsize
\resizebox{\textwidth}{!}{%
\begin{tabular}{lccccc}
\hline
construction & $E_0a$, Lanczos & $E_0a$, z-RCNW & $|\delta E_0|/\sigma_{\rm quad}$ & $\Delta E\,a$, Lanczos & $\Delta E\,a$, z-RCNW\\
\hline
$N$              & $1.20349(18)$ & $1.20348(20)$ & $0.03$ & -- & --\\
$NN,\ I=1,\ 1D$ & $2.40311(43)$ & $2.40302(46)$ & $0.15$ & $-0.00387$ & $-0.00394(21)$\\
$NN,\ I=0,\ 1D$ & $2.40207(41)$ & $2.40186(49)$ & $0.32$ & $-0.00491$ & $-0.00510(23)$\\
$NN,\ I=1,\ 3D$ & $2.40252(41)$ & $2.40315(46)$ & $1.03$ & $-0.00446$ & $-0.00381(21)$\\
$NN,\ I=0,\ 10D$& $2.40094(41)$ & $2.40190(49)$ & $1.49$ & $-0.00604$ & $-0.00506(23)$\\
\hline
\end{tabular}%
}
\caption{Ground-state energies $E_0a$ and two-nucleon energy shifts $\Delta E\,a=(E_0^{NN}-2E_0^{N})a$ for the five NPLQCD constructions. Lanczos values are from Table~1 of Ref.~\cite{Detmold:2026}; their shifts are formed from central values. z-RCNW errors are jackknife errors over 327 replicas, with $\Delta E$ evaluated replica by replica. $\delta E_0$ is the difference between the z-RCNW and Lanczos ground-state energies, and $\sigma_{\rm quad}^2=\sigma_{\rm Lanczos}^2+\sigma_{\rm JK}^2$ neglects the correlation between the two estimates.}
\label{tab:nplqcd_ground_states}
\end{table}

\section{Conclusions and outlook}
\label{sec:conclusions}

We have compared direct and indirect inverse-Laplace strategies for reconstructing spectral information from Euclidean correlators. Direct methods target regularized spectral objects, such as finite-resolution densities or inverse-Laplace-domain representations, and any extracted peaks are diagnostics of those reconstructed objects. Indirect methods return effective finite-state representations whose energies and weights can be useful, provided their stability is assessed against window choice, model order, and statistical noise. Smearing peak summaries with a common kernel provides the cleanest comparison across the methods considered here.

The controlled benchmarks show the expected pattern. With noiseless data, the separated and mildly overlapping spectra are reconstructed accurately, with the finite-exponential methods benefiting from an exact match to the toy model class and returning six states also for the crowded hard spectrum. With one-percent uncertainty on the correlator mean, the levels of the hard spectrum merge into typically two effective poles and the returned state counts are not robust, but the finite-resolution spectral structure remains a meaningful diagnostic.

In the NPLQCD application, z-RCNW finds the lowest-energy state in every jackknife replica for all five correlator constructions, and its ground-state energies differ from the Lanczos values of Ref.~\cite{Detmold:2026} by at most $1.49$ combined errors. For the single correlators, the two-nucleon energy shifts agree. For the correlator matrices, the z-RCNW shifts are smaller in magnitude than the block Lanczos ones by $3$--$4$ jackknife errors, a difference that a combined, covariance-aware analysis should resolve.

Taken together, these tests show that both direct and indirect strategies can provide useful spectral information, provided their outputs are interpreted at the resolution supported by the data. Next steps are to complete the noisy ILDF analysis with bootstrap and covariance propagation, quantify the systematic variation associated with model/order and window choices, and assess how the cross-method density comparison depends on the chosen resolution kernel.

\section*{Acknowledgements}

We thank the authors of Ref.~\cite{Detmold:2026} for making their correlator data publicly available. This work was supported by INFN under the research project, iniziativa specifica, QCDLAT.

\begingroup
\footnotesize
\setlength{\itemsep}{0pt}
\setlength{\parskip}{0pt}

\endgroup


\begin{thebibliography}{99}

\bibitem{Fischer:2020}
M. Fischer, B. Kostrzewa, J. Ostmeyer, K. Ottnad, M. Ueding and C. Urbach,
\emph{On the generalised eigenvalue method and its relation to Prony and generalised pencil of function methods},
\href{https://doi.org/10.1140/epja/s10050-020-00205-w}{\emph{Eur. Phys. J. A} {\bf 56} (2020) 206}
[\href{https://arxiv.org/abs/2004.10472}{\texttt{2004.10472}}].

\bibitem{Ostmeyer:2025}
J. Ostmeyer and C. Urbach,
\emph{The Truncated Hankel Correlator Method},
\href{https://arxiv.org/abs/2510.15500}{\texttt{arXiv:2510.15500}}.

\bibitem{Hansen:2019}
M. Hansen, A. Lupo and N. Tantalo,
\emph{Extraction of spectral densities from lattice correlators},
\href{https://doi.org/10.1103/PhysRevD.99.094508}{\emph{Phys. Rev. D} {\bf 99} (2019) 094508}
[\href{https://arxiv.org/abs/1903.06476}{\texttt{1903.06476}}].

\bibitem{Aliberti:2026}
M. Aliberti, F. Di Renzo, P. Dimopoulos and D. Gavriel,
\emph{A novel framework for spectral density reconstruction via quadrature-based Laplace inversion},
\href{https://doi.org/10.22323/1.518.0149}{\emph{PoS} {\bf LATTICE2025} (2026) 149}
[\href{https://arxiv.org/abs/2603.00764}{\texttt{2603.00764}}].

\bibitem{Wagman:2024}
M.L. Wagman,
\emph{Lanczos algorithm, the transfer matrix, and the signal-to-noise problem},
\href{https://doi.org/10.1103/pcvc-734h}{\emph{Phys. Rev. Lett.} {\bf 134} (2025) 241901}
[\href{https://arxiv.org/abs/2406.20009}{\texttt{2406.20009}}].

\bibitem{Hackett:2024}
D.C. Hackett and M.L. Wagman,
\emph{Block Lanczos algorithm for lattice QCD spectroscopy and matrix elements},
\href{https://doi.org/10.1103/fp74-q35q}{\emph{Phys. Rev. D} {\bf 112} (2025) 014514}
[\href{https://arxiv.org/abs/2412.04444}{\texttt{2412.04444}}].

\bibitem{Detmold:2026}
W. Detmold, A.V. Grebe, D.C. Hackett, M. Illa, R.J. Perry, P.E. Shanahan and M.L. Wagman,
\emph{Excited-state uncertainties in lattice-QCD calculations of hadron masses and scattering phase shifts},
\href{https://arxiv.org/abs/2601.22273}{\texttt{arXiv:2601.22273}}.

\end{thebibliography}
\end{document}